\PassOptionsToPackage{dvipsnames}{xcolor}
\documentclass[11pt,letterpaper]{article}
\usepackage[margin=1in]{geometry}
\usepackage{mathpazo}
\usepackage{microtype}
\usepackage[utf8]{inputenc}
\usepackage[T1]{fontenc}
\ifdefined\iclrfinalcopy
\else
\usepackage[margin=1in]{geometry}
\fi

\usepackage[dvipsnames]{xcolor}

\definecolor{niceRed}{RGB}{190,38,38}
\definecolor{niceYellow}{HTML}{f5b400}
\definecolor{blueGrotto}{HTML}{059DC0}
\definecolor{royalBlue}{HTML}{057DCD}
\definecolor{navyBlue}{HTML}{0B579C}
\definecolor{limeGreen}{HTML}{81B622}
\definecolor{lightRoyalBlue}{HTML}{def2ff}
\definecolor{pastelGreen}{HTML}{4CB944}

\usepackage{etoolbox}
\usepackage{calc}
\usepackage{soul}
\usepackage{float}
\usepackage{pifont}

\usepackage{array}
\usepackage{booktabs}
\usepackage{makecell}
\usepackage{longtable}
\usepackage{multicol}
\usepackage{multirow}

\usepackage{graphicx}
\usepackage{tikz}
\usepackage{pgfplots}
\pgfplotsset{compat=1.17}
\usepgfplotslibrary{fillbetween}

\usepackage{amsmath}
\usepackage{amssymb}
\usepackage{amsthm}
\usepackage{bbm}
\usepackage{blkarray}
\usepackage{dsfont}
\usepackage{mathtools}
\usepackage{nicefrac}
\usepackage{physics}
\usepackage{thm-restate}
\usepackage{mathrsfs}

\usepackage{typed-checklist}
\usepackage{enumitem}
\setlist[itemize]{itemsep=0pt}
\setlist[enumerate]{itemsep=0pt}
\usepackage{tcolorbox}
\usepackage[framemethod=TikZ]{mdframed}
\usepackage{changepage}

\usepackage[ruled, vlined, linesnumbered]{algorithm2e}

\usepackage[
  backref=true,
  backend=biber,
  natbib=true,
  style=alphabetic,
  sortcites=true,
  minbibnames=3,
  maxbibnames=999,
  mincitenames=1,
  maxcitenames=4,
  minalphanames=4,
  maxalphanames=10,
  doi=false,
  url=false,
  eprint=false,
  isbn=false,
]{biblatex}

\DeclareSortingTemplate{alphabeticlabel}{
  \sort[final]{%
    \field{labelalpha}%
  }
  \sort{%
    \field{year}%
  }
  \sort{%
    \field{title}%
  }
}

\AtBeginRefsection{\GenRefcontextData{sorting=ynt}}
\AtEveryCite{\localrefcontext[sorting=ynt]}
\usepackage{hyperref}
\hypersetup{
  colorlinks=true,
  urlcolor=blueGrotto,
  linkcolor=royalBlue,
  citecolor=navyBlue
}

\ifdefined\iclrfinalcopy
\else
\newrobustcmd{\kwhyper}{%
  \iffieldundef{keywords}
    {}
    {\ifkeyword{annalsStats}
      {\hypersetup{citecolor=Aquamarine}}
      {\ifkeyword{statistics}
        {\hypersetup{citecolor=pastelGreen}}
        {\ifkeyword{economics}
          {\hypersetup{citecolor=niceRed}}
          {}}}}%
}
\AtEveryCitekey{\kwhyper}
\fi

\usepackage[capitalise,noabbrev,nameinlink]{cleveref}

\theoremstyle{plain}
\newtheorem{theorem}{Theorem}[section]

\newtheorem{proposition}[theorem]{Proposition}

\newtheorem{inftheorem}{Informal Theorem}

\newtheorem{definition}{Definition}
\newtheorem*{definition*}{Definition}

\theoremstyle{definition}
\newtheorem{example}[theorem]{Example}
\newtheorem{remark}[theorem]{Remark}

\theoremstyle{remark}

\newcommand{\NoIndentAfterEnv}[1]{%
  \AfterEndEnvironment{#1}{\noindent\ignorespaces}%
}
\forcsvlist{\NoIndentAfterEnv}{%
theorem,corollary,proposition,lemma,fact,conjecture,claim,%
assumption,infassumption,problem,condition,infcondition,%
inftheorem,minftheorem,maintheorem,definition,definition*,%
example,remark,observation,proof,restatable,curvybox,%
question,model%
}

\renewcommand{\cref}{\Cref}

\crefname{section}{Section}{Sections}
\crefname{appendix}{Appendix}{Appendices}
\crefname{subappendix}{Appendix}{Appendices}
\Crefname{subappendix}{Appendix}{Appendices}
\crefname{theorem}{Theorem}{Theorems}
\crefname{lemma}{Lemma}{Lemmas}
\crefname{definition}{Definition}{Definitions}
\crefname{conjecture}{Conjecture}{Conjectures}
\crefname{corollary}{Corollary}{Corollaries}
\crefname{construction}{Construction}{Constructions}
\crefname{claim}{Claim}{Claims}
\crefname{observation}{Observation}{Observations}
\crefname{proposition}{Proposition}{Propositions}
\crefname{fact}{Fact}{Facts}
\crefname{question}{Question}{Questions}
\crefname{problem}{Problem}{Problems}
\crefname{remark}{Remark}{Remarks}
\crefname{example}{Example}{Examples}
\crefname{equation}{Equation}{Equations}
\crefname{algorithm}{Algorithm}{Algorithms}
\crefname{algocf}{Algorithm}{Algorithms}
\crefname{model}{Model}{Models}
\crefname{figure}{Figure}{Figures}
\crefname{subfigure}{Figure}{Figures}
\crefname{table}{Table}{Tables}
\crefname{inftheorem}{Informal Theorem}{Informal Theorems}
\crefname{infthm}{Informal Theorem}{Informal Theorems}
\crefname{infassumption}{Informal Assumption}{Informal Assumptions}
\crefname{minftheorem}{Main Informal Theorem}{Main Informal Theorems}
\crefname{maintheorem}{Main Theorem}{Main Theorems}
\crefname{assumption}{Assumption}{Assumptions}
\crefname{case}{Case}{Cases}
\crefname{condition}{Condition}{Conditions}
\crefname{infcondition}{Informal Condition}{Informal Conditions}

\newlist{asmpenum}{enumerate}{1}
\setlist[asmpenum]{label={\arabic*.},ref=\theassumption.{\arabic*}}
\crefname{asmpenumi}{Assumption}{Assumptions}

\makeatletter
\newcommand{\tagnum}[2]{%
  \refstepcounter{equation}%
  \tag{#1) \ (\theequation}%
  \protected@write\@auxout{}{%
    \string\newlabel{#2}{{\theequation}{\thepage}{}{equation.\theequation}{}}%
  }%
}
\makeatother

\newcommand{\qquadtext}[1]{\qquad\text{#1}\qquad}

\newcommand{\qquadand}{\qquadtext{and}}

\newcolumntype{L}[1]{>{\raggedright\let\newline\\\arraybackslash\hspace{0pt}}m{#1}}
\newcolumntype{C}[1]{>{\centering\let\newline\\\arraybackslash\hspace{0pt}}m{#1}}
\newcolumntype{R}[1]{>{\raggedleft\let\newline\\\arraybackslash\hspace{0pt}}m{#1}}

\mdfsetup{%
  backgroundcolor=white,
  roundcorner=4pt,
  linewidth=1pt
}

\newmdenv[
  backgroundcolor=lightgray!10,
  roundcorner=5pt,
  linecolor=black,
  linewidth=1pt,
  innertopmargin=5pt,
  innerbottommargin=0pt,
  innerleftmargin=10pt,
  innerrightmargin=10pt,
  skipabove=5pt,
  skipbelow=0pt
]{curvybox}

\DeclareMathAlphabet{\mathdutchcal}{U}{dutchcal}{m}{n}
\SetMathAlphabet{\mathdutchcal}{bold}{U}{dutchcal}{b}{n}
\DeclareMathAlphabet{\mathdutchbcal}{U}{dutchcal}{b}{n}

\DeclareMathAlphabet\urwscr{U}{urwchancal}{b}{n}
\DeclareMathAlphabet\rsfscr{U}{rsfso}{m}{n}
\DeclareMathAlphabet\euscr{U}{eus}{m}{n}
\DeclareFontEncoding{LS2}{}{}
\DeclareFontSubstitution{LS2}{stix}{m}{n}
\DeclareMathAlphabet\stixcal{LS2}{stixcal}{m}{n}

\def\abs#1{\left| #1 \right|}

\newcommand{\inbrace}[1]{\left\{#1\right\}}

\newcommand{\inparen}[1]{\left(#1\right)}

\newcommand{\N}{\mathbb{N}}

\newcommand\ind{\mathds{1}}

\newcommand{\zo}{\ensuremath{\inbrace{0, 1}}}

\makeatletter
\newcommand{\charfusion}[3][\mathord]{%
  #1{\mathpalette\charfusion@{{#2}{#3}}}%
}
\newcommand{\charfusion@}[2]{\charfusion@@#1#2}
\newcommand{\charfusion@@}[3]{%
  \ooalign{%
    \hfil$\m@th#1#2$\hfil\cr
    \hfil$\m@th#1#3$\hfil\cr
  }%
}
\makeatother

\renewcommand{\epsilon}{\varepsilon}

\makeatletter
\newcommand*{\tran}{{\mathpalette\@tran{}}}
\newcommand*{\@tran}[2]{\raisebox{\depth}{$\m@th#1\intercal$}}
\makeatother

\mathchardef\NABLA"272
\newcommand*{\Nabla}{\boldsymbol\NABLA}
\let\nabla\Nabla

\renewcommand{\tilde}{\widetilde}

\newcommand{\customcal}[1]{\mathcal{#1}} %

\providecommand{\cC}{\customcal{C}}

\providecommand{\cH}{\customcal{H}}

\providecommand{\cL}{\customcal{L}}

\providecommand{\cX}{\customcal{X}}

\newcommand{\eat}[1]{}

\renewcommand{\paragraph}[1]{\smallskip\noindent\textbf{#1}}

\newcommand{\paragraphsuccinct}[1]{\smallskip\noindent\textbf{#1}}
\newcommand{\paragraphit}[1]{\medskip \noindent\textit{#1}~}

\newcommand{\ie}{\textit{i.e.}}
\newcommand{\eg}{\textit{e.g.}}

\title{Non-Uniform Language Identification in the Limit}
\author{
  \begin{tabular}{C{7.5cm}C{7.5cm}}
    {\bfseries{Anay Mehrotra}} & {\bfseries{Amin Saberi}}\\
    Stanford University & Stanford University\\
    \mbox{\href{mailto:anaymehrotra1@gmail.com}{anaymehrotra1@gmail.com}} &
    \mbox{\href{mailto:saberi@stanford.edu}{saberi@stanford.edu}}\\[4mm]
    {\bfseries{Grigoris Velegkas}} & {\bfseries{Carey Yi}}\\
    Google Research & Stanford University\\
    \mbox{\href{mailto:gvelegkas@google.com}{gvelegkas@google.com}} &
    \mbox{\href{mailto:cyi06@stanford.edu}{cyi06@stanford.edu}}
  \end{tabular}
}
\date{}
 
\begin{document}

\maketitle
\begin{abstract}
We study language identification in the limit and ask when the number of examples needed for identification can be bounded independently of their order of presentation.
The learner must identify every target in the limit and be correct whenever it has observed a target-dependent number of distinct positive examples.
In learning theory, allowing the bound to depend on the target is known as a \emph{non-uniform} guarantee.
We characterize which countable collections admit non-uniform identification through a variant of Angluin's condition for identification in the limit, and similarly characterize the stronger requirement of \emph{uniform} identification, where the number of examples is the same for each target.
We extend these characterizations to variants studied in classical and recent work, asking whether they can overcome the obstacles to non-uniform identification.
Two variants relax what counts as a valid output: (1) accepting a language that differs from the target on finitely many strings, and (2) allowing the learner to output a list of up to $k$ guesses, one of which must be correct.
Two more variants give the learner additional information: (1) negative examples (\ie{}, strings outside the target), or (2) auxiliary labels, called \emph{colors,} that depend on the target and are attached either to each example or to each of its prefixes, as in \citet*{charikar2026globally,pmlr-v336-charikar26b}.
For some collections that are identifiable in the limit, non-uniform identification fails even with finitely many disagreements, lists of $k$ guesses, negative examples, or one of $m$ colors on each example, for any finite $k$ and $m$. 
In contrast, coloring each prefix of each example with one of just two colors, by a rule that does not depend on the collection, makes every countable collection of infinite languages non-uniformly identifiable.
\end{abstract}

\newcommand{\negvspace}{\vspace{0mm}}

\clearpage
\renewcommand{\contentsname}{Contents}
\tableofcontents
\clearpage

\section{Introduction}

How can a machine learn the rules of a language from examples?
\citet{gold1967language} formalized this question as language identification in the limit.
He argued that, since the rules of English cannot be written down explicitly, a machine designed to learn the structure of English ``will have to learn its rules from implicit information.''
In the model we study, a language is a set of finite strings over a fixed finite alphabet.
The learner knows a countable collection $\cL$ of candidate languages and observes examples $x_1,x_2,\ldots$ from an unknown target $L\in\cL$: they may arrive in any order and may be repeated, but every string in $L$ eventually appears.
After each example, the learner guesses a language from $\cL$; it is never told which strings lie outside $L$ or whether its guess is correct.
It is said to identify $L$ in the limit if all its guesses beyond some finite time are correct, \ie{}, they equal $L$.

\citet{gold1967language} showed that even the collection of regular languages cannot be identified in this model.
\citet{angluin1980} subsequently characterized the collections that are identifiable.
Identification in the limit only requires the learner to be correct eventually.
It says nothing about how many examples the learner needs, and even when identification is possible, this number need not be bounded in terms of the target alone.
The learner may have to wait for an example that rules out a competing candidate, and arbitrarily many distinct examples can arrive first.
For instance, consider the two languages consisting of all natural numbers and of the even numbers, encoded as strings.
A learner can guess the even numbers until it sees an odd number, after which it guesses all natural numbers forever; this identifies either target in the limit.
Yet an adversary can present arbitrarily many distinct even numbers before revealing an odd number.
Such a sequence is consistent with both targets, so no learner can ensure it outputs the correct target after any fixed number of distinct examples.

We ask when enough distinct examples suffice for identification without relying on the identity of these examples.
We require a learner that identifies every target in $\cL$ in the limit and, for each target $L\in\cL$, is correct whenever it has observed at least $d^*(L)$ distinct examples, where the finite bound $d^*(L)$ must hold for every order of presentation of $L$.
Following standard terminology in learning theory, we call this requirement \emph{non-uniform identification}.
Requiring one bound for the whole collection gives the stronger requirement of \emph{uniform identification}.
By definition, uniform identification implies non-uniform identification, which implies identification in the limit.

\paragraphsuccinct{Why non-uniform guarantees?}
Non-uniform and uniform identification both count the number of distinct examples the learner has seen, not the total number of examples.
This is necessary and standard \citep{kleinberg2024,li2024generation}, {as otherwise,} if two languages in $\cL$ share a string, an adversary can repeat it arbitrarily often.
{{Data-constrained scaling laws for language models make a similar distinction: repeated training data is worth less than fresh data} \citep{muennighoff2023scaling}.}
{Counting distinct examples lets us ask, for exact identification in Gold's model, \emph{whether enough distinct examples always suffice or whether particular informative examples must appear early.}}

{Non-uniform identification poses this question in the worst case:} since any finite subset of the target can appear first, the bound must hold even when the first examples delay the evidence that distinguishes the target.
Gold's criterion also requires success for every enumeration, but it lets the learner wait for this evidence, such as an odd number in the opening example, however late it arrives.

As in Gold's model, the amount of evidence needed may depend on the target: languages that are harder to distinguish within a collection may need more, and a common bound may not exist.
Such non-uniform guarantees have a long history in learning theory, including PAC learning \citep{benedek1994nonuniform,shalev2014understanding}, online learning \citep{lu2024inductive,hanneke2025bandit}, and language generation \citep{li2024generation,charikar2025exploring}.
In PAC learning, for example, finite unions of intervals on the real line admit no common sample bound, yet a union of $m$ intervals can be learned from a number of samples that grows with $m$ \citep{benedek1994nonuniform}.
Non-uniform identification brings this kind of guarantee to learning from positive examples.

\paragraphsuccinct{Identification and generation.}
Language generation in the limit, introduced by \citet{kleinberg2024}, is a useful comparison.
Here, the learner sees the same examples but {instead of guessing the identity of the target language, it tries to guess a fresh string from it and succeeds if eventually every output belongs to the target language.} %
Despite this close relationship, \citet{kleinberg2024} showed that generation is possible for every countable collection of infinite languages, while identification is impossible for many such collections.
This result sparked a burst of work on generation \citep[e.g.,][]{li2024generation,charikar2025exploring,kalavasis2025limits,kalavasis2024characterizations,mehrotra2026contamination,raman2025noisy,bai2026noise,peale2025representative,charikar2025pareto,hanneke2025union}, in which non-uniform guarantees are a recurring theme.
In particular, \citet{li2024generation} and \citet{charikar2025exploring} independently showed that every such collection admits non-uniform generation, \ie{}, a generator that always outputs an unseen string in the target after a target-dependent number of distinct examples.
Identification is in stark contrast: the opening example shows that non-uniform identification can fail even when identification in the limit is possible, as \citet{kleinberg2024} noted for a similar pair of languages.
In that example, a generator can always output an unseen even number, whereas an identifier must distinguish two targets sharing arbitrarily many distinct examples.

Identification has a much longer history than generation.
Since the work of \citet{gold1967language} and \citet{angluin1980}, many variants have been studied \citep[see][]{angluin1983inductive,jain1999systems,lange2008learning}, including identification with anomalies or bounded ``mind changes'' \citep{case1982machine,case1983comparison}, teams of learners \citep{smith1982power,jain1996computational}, probabilistic learners \citep{pitt1989probabilistic}, stochastic examples \citep{angluin1988identifying}, and noisy data \citep{stephan1997noisy}.
Recent work, motivated in part by generation, revisits identification by relaxing the requirement on the output \citep{charikar2025characterization,kalavasis2025limits,kalavasis2024characterizations} or by giving the learner auxiliary information, such as computational traces or annotations \citep{peng2026trace,pmlr-v336-charikar26b}.

\emph{Surprisingly, despite this long history, non-uniform identification has received little attention.}
Indeed, to our knowledge, no characterization of it is known.
This leaves two basic questions open.
\begin{itemize}[leftmargin=13pt,itemsep=0pt]
    \item[$\blacktriangleright$] \textbf{Q1:} First, what distinguishes non-uniformly identifiable collections from identifiable ones?
    \item[$\blacktriangleright$] \textbf{Q2:} Second, can relaxing the output requirements or providing auxiliary information, which make identification in the limit much more tractable, do the same for non-uniform identification? 
\end{itemize} 

\subsection{Our Contributions}
\label{sec:our-contributions}

Our first result characterizes non-uniform identification and helps answer \textbf{Q1}.

\begin{inftheorem}[Non-uniform identification; see \cref{non-unif-iden-char}]\label{inf:non-unif}
A countable collection $\cL$ is non-uniformly identifiable if and only if (i) every two distinct languages in $\cL$ have finite intersection, and (ii) for each $L\in\cL$, the proper subsets of $L$ that belong to $\cL$ have bounded size.

\end{inftheorem}
To see how \cref{inf:non-unif} answers \textbf{Q1}, compare it with \citet{angluin1980}'s characterization of identification in the limit:
Condition (ii) strengthens Angluin's tell-tale condition (see \cref{def:angluin}), while condition (i) is a new requirement.
{Condition (i) is necessary because non-uniform identification requires the learner to commit to a target $L$ after $d^*(L)$ distinct examples. If two languages share infinitely many strings, as in the opening example, an adversary can fool the learner: it presents more strings from their intersection than the non-uniform bound for either language allows and only then reveals a string that separates them, so the learner must commit to one language before this point and, hence, make a mistake in at least one case.}
Further, we also show that $\cL$ is uniformly identifiable exactly when its
\emph{intersection dimension}
\mbox{$I(\cL)=\sup_{L\neq L'\in\cL}\abs{L\cap L'}$
is finite (\cref{unif-iden-char}).}

Our next result gives an alternative, more combinatorial characterization of non-uniform identification.
It follows a common pattern in learning theory: once the uniform version of a problem is characterized, the non-uniform version is typically characterized by unions of uniformly learnable classes.
For example, a hypothesis class $\cH$ is non-uniformly PAC learnable if and only if $\cH=\bigcup_{n\geq1}\cH_n$ for classes $\cH_n$ of finite VC dimension \citep{benedek1994nonuniform}.
Similar characterizations are known for online learning and for language generation in the limit \citep{lu2024inductive,li2024generation}, but, surprisingly, not for identification in the limit.

\begin{inftheorem}[Union form; see \cref{non-unif-combo-char}]\label{inf:union}
A countable collection $\cL$ is non-uniformly identifiable if and only if $\cL=\bigcup_{n\geq1}\cC_n$ for uniformly identifiable collections $\cC_1\subseteq\cC_2\subseteq\cdots$, where each $\cC_n$ contains every language in $\cL$ that is a subset of a language in $\cC_n$.

\end{inftheorem}
Compared with PAC learning, the collections must be nested, $\cC_1\subseteq\cC_2\subseteq\cdots$, as in non-uniform generation's characterization \citep{li2024generation}.
Unlike generation, each $\cC_n$ must also be closed under sublanguages in $\cL$. 
Both requirements are necessary (see \cref{rem:union-requirements}), and the second adds to the differences between generation and identification in the limit.
The above thus gives a second answer to \textbf{Q1:} non-uniformly identifiable collections are exactly those built in this way from uniformly identifiable ones.
This puts non-uniform identification in a similar form as non-uniform PAC and online learning, with the \textit{intersection dimension} $I(\cC_n)$ playing the \mbox{role of the VC dimension of $\cH_n$.}

\paragraphsuccinct{Relaxed Outputs and Auxiliary Information.}
Our remaining results address \textbf{Q2}: whether relaxing the output requirements or providing auxiliary information in the input makes non-uniform identification possible for more collections. 
For simplicity, here we consider collections with only infinite languages (see \cref{sec:our-results} for the general statements).
For these collections, our characterization for non-uniform identification can be simplified: we only require Condition~(i) in \cref{inf:non-unif}, as Condition~(i) implies Condition~(ii).
{We begin with variants that relax the output requirements.}

\paragraphsuccinct{A. Relaxing the output.}
{First, we allow the learner to output $k\geq 2$ guesses for the target instead of just one, and the learner succeeds as long as one of the guesses is correct \citep{charikar2025characterization}.}
\begin{inftheorem}[$k$-list; see \cref{non-unif-k-iden-char-unstable}]\label{inf:klist}
A countable collection of infinite languages is non-uniformly $k$-list identifiable (without stability) {exactly when} every $k+1$ distinct {languages} have finite intersection.%
\end{inftheorem}

\citet{charikar2025characterization} introduced this relaxation and showed that a collection is $k$-list identifiable in the limit if and only if it is a union of $k$ collections that are each identifiable in the limit.
Our results show that the analogous decomposition fails for non-uniform identification:
indeed, if $A$, $B$, and $C$ are disjoint infinite sets, then $\{A\cup B,B\cup C,C\cup A\}$ is non-uniformly $2$-list identifiable (by \cref{inf:klist}), yet any split into two collections places two languages with infinite intersection in the same collection, violating Condition~(i) of \cref{inf:non-unif}.

{Regarding \textbf{Q2}, lists do help: the opening example, for instance, is non-uniformly $2$-list identifiable, since the learner can always output both languages.
They do not remove the obstacle behind condition (i) of \cref{inf:non-unif}, however: languages that share infinitely many strings cannot be told apart after any fixed number of distinct examples.
Lists only move this obstacle from pairs of languages to groups of $k+1$: if $k+1$ languages share infinitely many strings, non-uniform $k$-list identification fails, even when the collection is identifiable in the limit, as for $\{E\}\cup\{E\cup\{n\}\colon n\text{ odd}\}$, where $E$ is the set of even numbers.}

Our second relaxation, \emph{approximate identification}, allows one guess but relaxes {the notion of correctness}:
a guess is correct if it differs from the target on finitely many strings \citep{case1982machine}. %

\begin{inftheorem}[Approximate identification; see \cref{non-unif-approx-iden-char}]\label{inf:approx}
A countable collection of infinite languages is non-uniformly approximately identifiable if and only if every two languages in it that differ on infinitely many strings have finite intersection.

\end{inftheorem}
The uniform versions of \cref{inf:klist,inf:approx} replace these finiteness conditions with a common finite bound on the same intersections {(\cref{unif-k-iden-char-unstable,unif-approx-iden-char})}.
{Regarding \textbf{Q2}, approximate identification helps only with languages that differ on finitely many strings, since a guess among such languages is correct for each of them.
It does not help with languages that share infinitely many strings and also differ on infinitely many.
In particular, unlike lists, it does not handle the opening example, whose two languages share every even number and differ on every odd one.}

\paragraphsuccinct{B. Auxiliary information.}
In several parts of the LLM training pipeline, like supervised finetuning (SFT), LLMs might be trained not only on positive examples, but also on some auxiliary information about the process that generated them, \eg{}, the chain-of-thought (CoT).
Motivated by this, \citet{peng2026trace} studied identification in the limit with computational traces, and \citet{charikar2026globally,pmlr-v336-charikar26b} proposed a further abstraction where strings appear with additional information in the form of \emph{colors}; we study two instantiations of this setting, one where each string comes with a single (target-dependent) color (called terminal colorings), and one where each prefix of the string is given a color (called trace colorings).
\begin{inftheorem}[Colors; see {\cref{non-unif-color-dep-term-char,non-unif-idep-trace-color}}]
Let $\cL$ be a countable collection of infinite languages.
(i) If each example {is colored with one of $m\geq2$ colors}, rules permitting non-uniform identification of $\cL$ exist if and only if every {$m+1$} distinct languages in $\cL$ have finite intersection.
(ii) If each prefix of {each example is colored with one of two colors, every countable $\cL$ permits non-uniform identification.} %
\end{inftheorem}

{In the previous result, the condition in (i) coincides with that for $m$-list identification in \cref{inf:klist}, so these colorings face the same obstructions as lists.
Our results for uniform identification with colors (\cref{terminal-sep,trace-color-sep}) show that, with either kind of coloring, some collections of infinite languages cannot be uniformly identified with any finite number of colors.
Colors on prefixes, however, behave very differently, and they give the only positive answer to \textbf{Q2} among the variants we study.
Perhaps surprisingly, coloring prefixes of examples with just two colors suffices to make every countable collection of infinite languages non-uniformly identifiable, including collections that are not identifiable in the limit without colors.}

Lastly, we consider negative examples, \ie{}, strings outside the target, presented along with the positive ones.
This setting goes back to \citet{gold1967language} and is also motivated by post-training methods that learn from incorrect outputs \citep{zhu2026surprising}.
Interestingly, while Gold showed that identification with this type of information becomes possible for \emph{all} countable collections, our result shows that the set of non-uniformly identifiable collections \emph{shrinks} compared to the positive-only version.
The result is postponed to \cref{sec:our-results} (see \cref{non-unif-neg-iden-char,unif-neg-iden-char}).

\begin{table}[ht]
    \centering
    \Crefname{theorem}{Theorem}{Theorems}
    \setlength{\tabcolsep}{2.5pt}
    \begin{tabular}{@{}lccccc@{}}
        \toprule
        & \multirow{2}{*}{Standard Setting} & \multicolumn{2}{c}{Relaxing the Output}
          & \multicolumn{2}{c}{Auxiliary Information} \\
        \cmidrule(lr){3-4} \cmidrule(lr){5-6}
        & & $k$-list & Approximate & Colors & Negative Examples \\
        \midrule
        Non-Uniform & \cref{non-unif-iden-char} & \cref{non-unif-k-iden-char-unstable} & \cref{non-unif-approx-iden-char} & \cref{non-unif-iden-color-char} & \cref{non-unif-neg-iden-char} \\
        Uniform & \cref{unif-iden-char} & \cref{unif-k-iden-char-unstable} & \cref{unif-approx-iden-char} & \cref{unif-iden-color-char} & \cref{unif-neg-iden-char} \\
        \bottomrule
    \end{tabular}
\end{table}

\paragraphsuccinct{Technical Overview.}
We now explain some of the aspects of our techniques. Recall that the main obstacle to language identification in the limit is overgeneralization: an observer who sees only positive examples from $L$ may not distinguish it from its supersets. Angluin's condition characterizes exactly when such overgeneralization can be avoided, and it relies on the existence of ``tell-tales'': for every $L \in \cL$ there is a finite $T_L \subset L$ such that no proper sublanguage of $L$ in $\cL$ contains it. Crucially, these tell-tales might depend on the identities of particular elements. At a high level, to establish non-uniform guarantees, we need to pinpoint conditions that allow for tell-tale sets which do not depend on the identities of the elements, just their cardinality. It turns out that to achieve that we need to control the sizes of each language's proper sublanguages in $\cL$. %

As a warm-up, consider the collection {$\inbrace{\N}\cup \inbrace{\inbrace{1,2}, \inbrace{3,4,5},\inbrace{6,7,8,9},\dots}$}. A tell-tale for $\N$ is $T=\{1,3\}$, since all proper sublanguages of $\N$ in the collection are eliminated after seeing $T$. However, in non-uniform identification, we cannot afford to wait until we see $\{1,3\}$. In fact, no non-uniform guarantee is possible since for any claimed bound $d^*(\N)$ on how many examples an identifier needs to see to identify $\N$, the adversary can find another language $L$ with at least 
$d^*(\N)$ elements, enumerate those, and create ambiguity between $\N$ and  $L$. If the adversary continues enumerating $L$, every later prefix can still be extended to an enumeration of $\N$. The threshold for $\N$ therefore forces the identifier to keep guessing $\N$, so it never identifies $L$. In general, proper sublanguages in $\cL$ of unbounded size lead to these types of issues{. In contrast,} if all such sublanguages have bounded size, seeing sufficiently many examples simultaneously rules out all these sublanguages (acting as a tell-tale).
{
For languages that have infinite size, we additionally need to control the sizes of intersections of pairs of languages; as otherwise, like the example in the introduction, if a pair of languages has infinite intersection, then the adversary can keep presenting new examples from the intersection. These two ideas together are sufficient to give a characterization of non-uniform identification.}
{Both of them} can be naturally adapted to obtain a characterization of uniform identification by requiring a common bound on the sizes of pairwise intersections, which also bounds the sizes of proper sublanguages in the collection. In general, this high-level principle of converting non-uniform results to uniform results is applied to the other settings we consider.

Perhaps our most technically involved results are on colorings, where we use auxiliary colors to reduce intersection sizes to make collections non-uniformly or uniformly identifiable. 
In the non-uniform case, with trace colorings this is not too difficult since we get many colors for long strings (\cref{non-unif-idep-trace-color}), and for terminal colorings this is possible by directly coloring strings differently in the languages which share them (provided there are not too many languages which share the string) (\cref{non-unif-color-dep-term-char}). 
However, uniform colorings are much more {challenging}. For example, attempting to upgrade the conditions on classes that make them non-uniformly identifiable with terminal colorings by requiring a global bound on intersection sizes still does not prevent unbounded blowup of pairwise intersections if there are many such different intersections (even though this technique works for many of our other settings). 
We show this with a carefully constructed example: representing languages as points of finite planes and strings as low-degree polynomials passing through them, we can ensure that any three distinct languages share at most one string, while each string lies in more languages as the plane grows. For any terminal coloring with finitely many colors, many of the languages containing a string must give it the same color, so on average two languages from the same plane agree in color on more shared strings as the plane grows. Each pair agrees in color on only finitely many strings, but no single bound holds for all pairs, so uniform identification fails (see \cref{terminal-sep}).

Lastly, we highlight that for the rest of the settings we consider, natural strategies to obtain the results fail. 
For instance, \citet{charikar2025characterization} showed that a collection is $k$-list identifiable in the limit if and only if it can be written as a union of $k$ identifiable collections. As we explained earlier, the same qualitative result does not go through for non-uniform identification, hence we need to carefully reason about properties of $k$-wise intersections. Moreover, for non-uniform approximate identification a natural approach is to consider the collection $\tilde{\cL}$ where all languages that differ on finitely many elements are replaced by a ``representative'', and ask that $\tilde{\cL}$ is non-uniformly identifiable. However, we show in \cref{approx-appendix} that this is not sufficient to get a tight characterization.

\subsection{Further Related Work}

\paragraphsuccinct{Non-uniform learning.}
The non-uniform learning results discussed above share a common structure: a class is learnable if and only if it is a countable union of classes that each admit a uniform guarantee.
For probably approximately correct (PAC) learning, these are classes of finite VC dimension \citep{benedek1994nonuniform}; for online learning, they are classes of finite Littlestone dimension \citep{lu2024inductive}.
\citet{hanneke2025marginal} study a complementary PAC model in which the learning rate may depend on the distribution of inputs, but the same rate must hold for every target concept.
Their results also sharpen target-dependent PAC bounds.

\paragraphsuccinct{Language identification and generation.}
Classical identification and its variants form a broad literature; see \citet{jain1999systems}.
Recent work studies list identification \citep{charikar2025characterization}, computational traces \citep{peng2026trace}, and color annotations that do not depend on an underlying machine \citep{pmlr-v336-charikar26b}.
\citet{charikar2026globally} show that two terminal colors suffice for ordinary identification of every countable collection of infinite languages.
Our characterization shows that no fixed finite terminal-color palette suffices for non-uniform identification of every such collection.
The generation literature also studies how much of the target language a generator can produce and whether its set of possible outputs eventually stops changing \citep{kalavasis2025limits,kalavasis2024characterizations}, as well as tolerance to incorrect or missing examples \citep{mehrotra2026contamination}.

\section{Preliminaries}

{We now} introduce notation and formally define the identification problems we study.
Let $\Sigma$ denote a finite alphabet (for instance, $\Sigma$ can be $\zo$ or the English alphabet). 
A language $L$ is a subset of $\Sigma^*$, where $\Sigma^*$ is the set of finite strings over $\Sigma$. We assume throughout that languages are nonempty.
{We write $\cX=\Sigma^*$ and call it the example space.}
{A \emph{language class}, or collection, $\cL$ is a nonempty countable set of languages.}
{Without loss of generality, we fix an enumeration $\cL=\inbrace{L_1,L_2,\dots}$ without repetitions, so that each language has a unique index.} 
{For languages $L$ and $L'$, we write $\abs{L}$ for the cardinality of $L$ and $L\triangle L'=(L\setminus L')\cup(L'\setminus L)$ for their symmetric difference.} We write $\N=\{1,2,\dots\}$.

{An identification algorithm, or \textit{identifier}, $M$ maps each finite sequence of strings in $\cX$ to the index of a language in $\cL$.}
Language identification is modeled as a game between an identifier $M$ and an adversary. 
{The adversary is all-knowing: it has unbounded computational power and knows $M$.} 
{First, the adversary selects a target language $L\in\cL$ and an \emph{enumeration} $S=(x_1,x_2,\dots)$ of $L$: an infinite sequence of strings in $L$ in which every string of $L$ appears at least once.
We write $S_t=\inbrace{x_1,\dots,x_t}$ for the set of distinct examples observed by round $t$.}
{In each round $t$, the adversary shows $x_t$, and the identifier outputs the index $M(x_1,\dots,x_t)$.} 
{The identifier's goal is to output the index of the target in all but finitely many rounds.}

\begin{definition}[Identification in the limit \cite{gold1967language}]\label{iden-def}
Fix a language class $\cL$ and an identifier $M$.
We say $M$ identifies $L\in\cL$ in the limit if, for all enumerations $S$ of $L$, there exists a finite round $d^*(L,S)$ such that $M$ outputs the index of $L$ for all rounds $t\geq d^*(L,S)$. 
We say $M$ identifies the entire class $\cL$ in the limit if it identifies $L$ in the limit for all $L\in\cL$.

\end{definition}
\citet{gold1967language} introduced the problem of language identification in the limit and provided several necessary or sufficient conditions for a collection $\cL$ to be identifiable.
Subsequently, \citet{angluin1980} {characterized the classes that are identifiable in the limit}.
{Roughly speaking}, {each language must be distinguishable from its proper sublanguages in $\cL$ by a finite set of its strings}. %
\begin{theorem}[{\citealp{angluin1980}}]
\label{angluin1980}
\label{def:angluin}
A language class $\cL$ is identifiable in the limit if and only if {every $L\in\cL$ has a \emph{tell-tale}, \ie{}, a finite set $T\subseteq L$ such that $T\nsubseteq L'$ for every $L'\in\cL$ with $L'\subsetneq L$}.

\end{theorem}
One limitation of language identification in the limit is that we have no guarantees on the sample complexity of $M$. More precisely, the identifier may take arbitrarily many rounds until it succeeds, depending on both the target language and enumeration. A natural strengthening of identification in the limit then requires \emph{uniformity} of the sample complexity of the identifier over enumerations. %

\begin{definition}[Non-uniform identification in the limit]\label{non-unif-iden-def}
We say identifier $M$ non-uniformly identifies $L\in\cL$ in the limit if $M$ identifies $L$ in the limit and there exists a positive integer threshold $d^*(L)$ such that, for every enumeration $S$ of $L$, $M$ outputs the index of $L$ in every round $t$ with $\abs{S_t}\geq d^*(L)$.
We say $M$ non-uniformly identifies $\cL$ in the limit if it non-uniformly identifies every $L\in\cL$.

\end{definition}
As discussed in the introduction, non-uniform guarantees have a long history in learning theory, including PAC learning \citep{benedek1994nonuniform,shalev2014understanding} and online learning \citep{lu2024inductive,hanneke2025bandit}.
Such guarantees were studied for language generation in the limit by \citet{li2024generation,charikar2025exploring}.
We can further strengthen this to uniform identification in the limit.

\begin{definition}[Uniform identification in the limit]\label{unif-iden-def}
We say identifier $M$ uniformly identifies $\cL$ in the limit if it {identifies every language in} $\cL$ in the limit and there exists {a common positive integer threshold }$d^*$ such that{, for every target $L\in\cL$ and every enumeration of $L$, $M$ outputs the index of $L$ in every round $t$ with $\abs{S_t}\geq d^*$}. 
\end{definition}

\section{Our Results}\label{sec:our-results}

\subsection{Characterization of Identification in the Limit}

Our first result{, whose proof appears in \cref{standard-appendix},} characterizes {non-uniform identification}. %

\begin{samepage}
\begin{theorem}[Characterization of Non-Uniform Identifiability]\label{non-unif-iden-char} Language class $\cL$ is non-uniformly identifiable in the limit if and only if both of the following hold:
\begin{enumerate}[itemsep=0pt]
    \item For all {distinct} $L,L'\in\cL$, $\abs{L\cap L'}<\infty$.
    \item For each {$L\in\cL$, there exists $d\in\N$} such that $|L'|<d$ for all {$L'\in\cL$ with }$L'\subsetneq L$.
\end{enumerate}
    
\end{theorem}
\end{samepage}

{Recall that Angluin's characterization (\cref{angluin1980}) requires each $L\in\cL$ to have a finite tell-tale.} This helps the identifier avoid getting stuck on supersets of the target: {since it sees no negative examples, the identifier never sees evidence against a superset of the target.}
Condition~(2) strengthens this requirement: it bounds the sizes, not the number, of proper sublanguages of $L$. Equivalently, every sufficiently large finite set of strings of $L$ is a tell-tale.
Condition~(1) {is a new requirement.}
A learner that only needs to be correct eventually can wait for a string that separates two languages, but a {non-uniform} guarantee forces it to commit after finitely many distinct examples, which is impossible if two languages share infinitely many strings.

\begin{example}
    To see why Condition~(2) is needed even when every language has a tell-tale, consider the collection $\inbrace{\N}\cup \inbrace{\inbrace{1,2}, \inbrace{3,4,5},\inbrace{6,7,8,9},\dots}$. 
    This collection is identifiable in the limit as $\inbrace{1,3}$ is a tell-tale for $\N$ and each finite language is its own tell-tale.
    {However, it violates Condition~(2) of \cref{non-unif-iden-char}.}
    Indeed, given any claimed non-uniform bound $d^*(\N)$, the adversary can always choose a finite language with more than $d^*(\N)$ elements and enumerate it so the identifier cannot separate this language from $\N$ in only $d^*(\N)$ distinct examples. If the adversary continues enumerating the finite language, every later prefix can still be extended to an enumeration of $\N$, so the identifier must keep guessing $\N$, so it never identifies the finite language.

\end{example}
{Our next result, \cref{unif-combo-char}, characterizes uniform identification through a combinatorial dimension, analogous to the Littlestone dimension for online learning \citep{littlestone1988learning} and the closure dimension for language generation \citep{li2024generation}.} {Its proof appears in \cref{standard-appendix}.}

\begin{definition}
    Define the \emph{intersection dimension} of a collection $\cL$ as $I(\cL)\coloneqq \sup_{L\neq L'\in\cL}\abs{L\cap L'}$.

\end{definition}

\begin{theorem}\label{unif-combo-char}
    Language class $\cL$ is uniformly identifiable in the limit if and only if $I(\cL)<\infty$.

\end{theorem}
{We can reformulate this characterization in the style of \cref{non-unif-iden-char}, as a bound on the sizes of intersections of distinct languages in $\cL$ (\cref{unif-iden-char}).}
{The combinatorial intersection dimension is useful as it gives a second characterization of non-uniform identification:}

\begin{theorem}\label{non-unif-combo-char}
    Language class $\cL$ is non-uniformly identifiable in the limit if and only if there exists a non-decreasing sequence of classes $\cC_1\subseteq\cC_2\subseteq \dots$ with $\cL=\bigcup_{n=1}^\infty \cC_n$ such that
    \begin{align*}
        I (\cC_n)<\infty
        \qquadand 
        \text{if $L\in \cC_{i+1}\setminus\cC_i$, then $L\not\subset L'$ for all $L'\in\cC_i$}\,.
    \end{align*}
    
\end{theorem}
This perspective places online learning, language generation, and language identification in a common framework.
In each, a class is non-uniformly learnable exactly when it is a union of uniformly learnable classes, but the union needs more structure as we move from online learning to generation and then to identification.
For online learning, as for PAC learning \citep{benedek1994nonuniform}, any countable union suffices \citep{lu2024inductive}.
For generation, the elements of the union must be nested \citep{li2024generation}.
For identification, \cref{non-unif-combo-char} additionally requires the second condition above.
These requirements are necessary (see \cref{rem:union-requirements}). {The proof of \cref{non-unif-combo-char} appears in \cref{standard-appendix}.} %

\subsection{\texorpdfstring{$k$}{k}-list Identification in the Limit}

 In $k$-list identification, the identifier outputs a list of at most $k$ distinct indices in each round, rather than a single index, and succeeds if, after some finite round, every output list contains the target's index \citep{charikar2025characterization}. We consider two variants: in \emph{stable} $k$-list identification, the list must eventually stop changing, while in \emph{unstable} $k$-list identification, it may keep changing as long as it contains the target. In the non-uniform and uniform versions, the threshold counts distinct examples and guarantees inclusion of the target. Stability requires eventually outputting the same object on each enumeration. The unstable variant has roots in team learning \citep{smith1982power,jain1996computational}, and \citet{charikar2025characterization} characterized the collections that are $k$-list {identifiable (with instability)}.
We first characterize non-uniform $k$-list identification {without stability}  (see \cref{klist-appendix} for a proof):
\begin{theorem}\label{non-unif-k-iden-char-unstable}
    A countable language class $\cL$ is non-uniformly $k$-list identifiable in the limit (without stability) if and only if both of the following conditions hold:
    \begin{enumerate}[leftmargin=15pt,itemsep=2pt]
        \item Every intersection of $k+1$ {distinct }languages is finite.
        \item For every $k$ distinct $L_1,\dots,L_k\in\cL$, there is a finite bound on $|F|$ over all $F\in\cL\setminus\{L_1,\dots,L_k\}$ with $F\subseteq L_1\cap\cdots\cap L_k$.
    \end{enumerate}

\end{theorem}

We show the following separation between stable and unstable non-uniform $k$-list identification:
\begin{proposition}\label{non-unif-k-iden-separation} Consider the language class $\cL=\{\N,A_1,A_2,\dots\}$ where $A_n=\{1,\dots, n\}$. Then $\cL$ is non-uniformly {$2$-list identifiable in the limit without stability, but} not non-uniformly $k$-list identifiable with stability for any finite $k$.

\end{proposition}
{In the uniform case, both variants share a characterization} (\cref{unif-k-iden-char-unstable}).%
{This is because an identifier could use knowledge of the target-independent uniform bound.}
The proof of this result is in \cref{klist-appendix}.
For $k\geq 2$, neither Angluin's condition nor the conditions of \cref{non-unif-k-iden-char-unstable} imply the other. In \cref{non-unif-k-iden-separation}, every finite subset of $\N$ lies in some $A_n$, so $\N$ has no tell-tale. Conversely, let $E$ be the even numbers. The class consisting of $E$ and all $E\cup\{n\}$ for odd $n$ is identifiable in the limit (guess $E$ until an odd number appears), yet any $k+1$ members share $E$.

\subsection{Approximate Identification in the Limit}

{Our second relaxation is approximate identification in the limit, which allows one guess but} deems guesses that differ from the target {on finitely many strings} as correct. {This relaxation goes back to identification with anomalies \citep{case1982machine,case1983comparison}; see also \citet{jain1999systems}.} %

{Formally, $M$ approximately identifies $L\in\cL$ in the limit if, after some finite round, every output of $M$ has finite symmetric difference with $L$. As with lists, we say $M$ is \emph{stable} if its outputs must eventually stop changing and \emph{unstable} if they may keep changing. Non-uniform and uniform approximate identification add bounds on the number \mbox{of distinct examples, as in \cref{non-unif-iden-def,unif-iden-def}.}}

{Unlike  $k$-list identification (\cref{non-unif-k-iden-separation}),} stable and unstable approximate identification are equivalent, since {an unstable identifier becomes stable if it outputs} a fixed representative of its original guess under {the equivalence relation of finite symmetric difference} (see \cref{approx-appendix}).

{Our next result characterizes non-uniform approximate identification and} {generalizes \cref{non-unif-iden-char}}:

\begin{samepage}
\begin{theorem}\label{non-unif-approx-iden-char}
    Language class $\cL$ is non-uniformly approximately identifiable in the limit (with or without stability) if and only if both of the following hold:
    \begin{enumerate}[leftmargin=15pt,itemsep=0pt]
        \item For all $L,L'\in\cL$, either $\abs{L\cap L'}<\infty$ or $|L\triangle L'|<\infty$.
        \item For each $L\in\cL$, there is $d\in\N$ with $|L'|<d$ for all {$L'\in\cL$ with }$L'\subset L$ {and} $|L\setminus L'|=\infty$.
    \end{enumerate}

\end{theorem}
\end{samepage}

The uniform characterization appears in \cref{unif-approx-iden-char}. Angluin's condition and the conditions of \cref{non-unif-approx-iden-char} are incomparable. The class $\{2\N,\N\}$ is identifiable in the limit, but its two languages have infinite intersection and infinite symmetric difference. Conversely, on $\{\N\}\cup\{\N\setminus\{n\}:n\geq1\}$, the constant guess $\N$ is always approximately correct, yet $\N$ has no finite tell-tale.

\subsection{Characterization of Identification in the Limit with Colors}\label{color-appendix}

{Next, we turn to variants that give the learner auxiliary information (see \cref{sec:our-contributions} for motivation). Inspired by chain-of-thought training, \citet{peng2026trace} studied identification from examples annotated with the computational traces that produced them, and \citet{charikar2026globally,pmlr-v336-charikar26b} abstracted such annotations as \emph{colors}. We adopt the latter, more general setting.}

\begin{definition}
    Consider a set $P$, which we call the \emph{palette}. Given a language class $\cL$, a coloring scheme is a collection of coloring functions $\{c_L\}_{L\in\cL}$ where $c_L:L\to P^*$. In other words, coloring functions are language-dependent functions mapping strings to finite sequences of colors from $P$.

\end{definition}

{The identifier knows the coloring scheme and, in each round $t$, observes the example $x_t$ together with its colors $c_L(x_t)$ under the target $L$.} {Our next result{, whose proof appears in \cref{colors-appendix},} characterizes non-uniform identification in the limit with colors:}

\begin{theorem}\label{non-unif-iden-color-char} 
    For $L,L'\in\cL$, let $B(L,L',c)\coloneqq\{x\in L\cap L':c_{L'}(x)=c_L(x)\}$.
    Language class $\cL$ is non-uniformly identifiable in the limit with {coloring functions} $\{c_L\}_{L\in\cL}$ if and only if:
    \begin{enumerate}[leftmargin=15pt,itemsep=0pt]
        \item For each $L\in\cL$, there exists $d\in\N$ such that $|L'|<d$ for every $L'\in\cL$ with $L'\subsetneq L$ and $c_{L'}(x)=c_L(x)$ for every $x\in L'$.
        \item For all distinct $L,L'\in\cL$, $|B(L,L',c)|<\infty$.
    \end{enumerate}

\end{theorem}

We present a characterization of the uniform setting in \cref{colors-appendix}.

\paragraphsuccinct{{Trace colorings.}}
{A \emph{trace coloring} assigns a color to every prefix of a string. Formally, each $L\in\cL$ has a \emph{trace function} $\tr_L$ that maps every finite prefix of a string in $L$ to a color in $P$, and its trace coloring function is $c_L(x_1x_2\cdots x_n)=(\tr_L(\varepsilon),\tr_L(x_{\leq 1}),\dots,\tr_L(x_{\leq n}))$. \citet{pmlr-v336-charikar26b} introduced these colorings and showed that any countable collection of languages over alphabet $\Sigma$ can be identified in the limit with $\abs{\Sigma}+1$ trace colors, but did not study non-uniform identification.} 

Equipped with \cref{non-unif-iden-color-char}, we can ask when a coloring scheme exists that makes a given class non-uniformly or uniformly identifiable.  
{Our next result{, whose proof appears in \cref{colors-appendix},} shows that trace colors greatly expand} the set of language classes which are non-uniformly identifiable in the limit.
In fact, we are able to ensure that the coloring function has an additional desirable property called \emph{collection independence}:
concretely, collection independence requires a set of coloring functions $\{c_L\}_{L\subset\Sigma^*}$ such that their restrictions to (suitably defined) collections $\cL$ result in a (non)-uniformly identifiable collection. 
In other words, we require each coloring function $c_L$ (for $L\subset \Sigma^*$) to be independent of the collection $\cL$.
\begin{theorem}\label{non-unif-idep-trace-color} There {is} a collection independent trace coloring scheme using two colors that makes every countable collection of languages non-uniformly identifiable in the limit with color traces. 

\end{theorem}
{This is the only variant we study in which every class that is identifiable in the limit becomes non-uniformly identifiable; in fact, so does every countable class. Uniform identification, however, can still fail: some class is not uniformly identifiable with any trace coloring scheme over a finite palette, even one that depends on the class (\cref{trace-color-sep}).}
{It is an interesting open question to identify collections that become uniformly identifiable by some trace coloring scheme with a finite palette.}\\[1mm]
\paragraphsuccinct{Terminal colorings.}
Another type of coloring function of recent interest is a \emph{terminal coloring}{, which assigns a single color to each string, \ie{}, $c_L\colon L\to P$.} {Our next result, proved in \cref{colors-appendix}, shows that they are much weaker than trace colorings, even though \citet{charikar2026globally} show that every countable collection of infinite languages becomes identifiable with just a two-color collection-independent terminal coloring scheme.}%

\begin{theorem}\label{non-unif-color-dep-term-char} For $k\geq 2$, there exists a collection dependent terminal coloring scheme using $k$ colors that makes {a }countable collection $\cL$ non-uniformly identifiable in the limit with {colors} if and only if every intersection of $k+1$ {distinct }languages in $\cL$ is finite.

\end{theorem}

{This scheme must depend on the collection: for every collection independent terminal coloring scheme, some collection that satisfies this condition is not non-uniformly identifiable (\cref{no-ind-term-coloring-non-unif}). As with trace colorings, uniform identification can still fail, even if we enforce a global bound on the intersection size from \cref{non-unif-color-dep-term-char}:}

\begin{proposition}\label{terminal-sep}
    There exists a language class {in which every three distinct languages share at most one string, but which is} not uniformly identifiable in the limit with any terminal coloring scheme using any finite number of colors.

\end{proposition}

{The idea is that although every three languages share at most one string, any finite palette forces some pair of languages to share many strings on which their colors agree. 
See \cref{colors-appendix} for the construction and proof.}

\subsection{Characterization of Identification in the Limit with Negative Examples}\label{negative-identification-subsection}

{Finally, we study identification with negative examples (see \cref{sec:our-contributions} for motivation): the identifier sees strings both in and outside the target, each labeled with whether it belongs to the target. This is Gold's model of learning from an informant \citep{gold1967language}.}
{Formally, the adversary selects a target $L\in\cL$ and an enumeration $S=((x_1,b_1),(x_2,b_2),\dots)$ in which every string of $\Sigma^*$ appears at least once, with $b_t=1$ if $x_t\in L$ and $b_t=0$ otherwise. Then, in round $t$, the identifier sees $(x_t,b_t)$ and outputs an index. The identifier's goal is to correctly guess the index of the target language, and in particular to succeed in the limit (for all but a finite number of rounds). Identification in the limit and its non-uniform and uniform versions are defined as in \cref{iden-def,non-unif-iden-def,unif-iden-def}.}

{Negative examples greatly enlarge the set of identifiable classes: indeed, simply outputting the first language consistent with the labeled examples identifies every countable class in the limit \citep{gold1967language}. This rule works as it cannot get stuck on a superset $S$ of the target, since a negative example eventually rules $S$ out. We next show that for non-uniform identification, negative examples surprisingly have the \emph{opposite} effect: \mbox{fewer classes are non-uniformly identifiable with them than without.}}

\begin{theorem}\label{non-unif-neg-iden-char}
    Language class $\cL$ is non-uniformly identifiable in the limit with negative examples if and only if for all {distinct }$L,L'\in\cL$, $\abs{(L\cap L')\cup (L^C\cap L'^C)}<\infty$.

\end{theorem}
 {Intuitively, the set of identifiable collections shrinks because} the thresholds also count negative examples; the adversary can delay distinguishing examples by presenting strings that lie in both or in neither of two candidate languages.
For example, the class $\cL=\{\{1\},\{2\}\}$ over the domain $\N$ is non-uniformly identifiable in the standard setting, but not non-uniformly identifiable with negative examples, since the adversary can present arbitrarily many strings outside both languages.
See \cref{unif-neg-iden-char} for a characterization of uniform identification in the limit with negative examples, which requires a uniform bound on {the size of these sets}. {Both proofs appear in \cref{negative-examples-appendix}.} In fact, no collection with three or more languages satisfies the condition in \cref{non-unif-neg-iden-char}: at each string, two of any three languages receive the same label, so some pair of them agrees on infinitely many strings. Hence, with negative examples, the non-uniformly identifiable collections are exactly the collections $\{L\}$ and the pairs $\{L,L'\}$ in which $L$ and $L'$ disagree on all but finitely many strings, and each of them is also uniformly identifiable by \cref{unif-neg-iden-char}.

\section{Conclusion} 

We study non-uniform identification in the limit, which, perhaps surprisingly, has received little attention despite the long line of work on identification in the limit and its many variants \citep{gold1967language,angluin1980,jain1999systems,lange2008learning,charikar2025characterization,pmlr-v336-charikar26b}.
We characterize the collections that are non-uniformly identifiable (\cref{non-unif-iden-char}) and give a second, union-form characterization (\cref{non-unif-combo-char}).
This union-form characterization has a similar form to non-uniform characterizations of PAC and online learning. 
It, however, has some crucial differences from the characterization of non-uniform generation \citep{li2024generation} (\cref{sec:our-contributions}), adding to the differences between these two seemingly similar problems. %
As one might expect, our characterization is more restrictive than Angluin's characterization of identification in the limit \citep{angluin1980}.
We then ask whether classic and recent variants of identification close this gap (\textbf{Q2}).
They are of two types: those that relax the output, by allowing a list of $k$ guesses \citep{charikar2025characterization} or a guess that differs from the target on finitely many strings \citep{case1982machine}, and those that give the learner auxiliary information: colors on examples \citep{charikar2026globally,pmlr-v336-charikar26b} or negative examples \citep{gold1967language}.
We characterize non-uniform identification in each variant (\cref{non-unif-k-iden-char-unstable,non-unif-approx-iden-char,non-unif-iden-color-char,non-unif-neg-iden-char}).
Most of these variants do not close the gap, and negative examples even shrink the class of non-uniformly identifiable collections.
One exception is colors on prefixes of examples, which is motivated by auxiliary information provided by chain-of-thought traces during post-training \citep{peng2026trace,pmlr-v336-charikar26b}.
These do close the gap: surprisingly, with just two colors, every countable collection of infinite languages is non-uniformly identifiable (\cref{non-unif-idep-trace-color}).

\printbibliography[heading=bibintoc]

\appendix
\section{Full Results and Proofs}

\subsection{Full Results and Proofs for Identification in the Limit}\label[appendix]{standard-appendix}

In this section, we present full proofs for our results characterizing non-uniform and uniform identification in the standard setting. We begin with our characterization of non-uniform identification.%
\begin{proof}[Proof of \cref{non-unif-iden-char} (Characterization of non-uniform identifiability)]
    We first prove sufficiency and then necessity.
    
    \paragraphit{Part 1 (Sufficiency):}
    Suppose both conditions (1) and (2) hold. Consider the following algorithm: the identifier in round $t$ outputs the index of the lowest-indexed language $L_j$ such that $S_t\subseteq L_j$ and $S_t\nsubseteq L'$ for all {$L'\in\cL$ with $L'\subsetneq L_j$, where} $S_t$ is the set of examples seen so far. {Such an $L_j$ exists for valid $S_t$ by Condition~(2); on other inputs, output index $1$.} In other words, the identifier outputs the first language consistent with the examples seen so far for which it is sure the target is not one of its proper sublanguages in $\cL$. Now fix target language $L_\ell$. We claim this algorithm identifies $L_{\ell}$ in a uniform number of distinct examples independent of its enumeration. Consider any $L_i$ with $i<\ell$. If $L_{\ell}\not\subset L_{i}$, we must see an example from $L_\ell\setminus L_i$ after at most $s_i\coloneqq\abs{L_\ell\cap L_i}+1$ distinct examples and our identifier will rule out $L_i$. If $L_{\ell}\subset L_i$, the identifier will never output $L_i$ since $S_t\subseteq L_\ell$. {Set $s_i=0$ in this case and interpret an empty maximum as $0$.} This shows that no language appearing before $L_{\ell}$ is output by the identifier after seeing $\max_{i<\ell}s_i$ distinct examples. Finally, we must ensure the identifier rules out all proper sublanguages of $L_\ell$ in $\cL$ in a uniform number of distinct examples (so that the identifier will output $\ell$ after ruling out all previous indices). {Let $d$ be the bound in Condition~(2) for $L_\ell$.} This is true because {Condition~(2)} ensures that no matter which $d+1$ distinct elements we see, they cannot be consistent with any proper sublanguage of $L_\ell$ in $\cL$. Hence, after at most $d^*(L_\ell)=\max(d+1,\max_{i<\ell}s_i)$ distinct examples, the identifier will only output $\ell$. {If $L_\ell$ is finite and this bound exceeds $\abs{L_\ell}$, then once $S_t=L_\ell$, $L_\ell$ is eligible and every earlier language is inconsistent or ineligible, so it is identified in the limit.} Therefore, $\cL$ is non-uniformly identifiable in the limit.

    \paragraphit{Part 2 (Necessity):}
    Let $d^*(L)$ be the threshold for $L$. If a proper sublanguage $L'\in\cL$ had at least $d^*(L)$ elements, start an enumeration of $L'$ with that many distinct examples. Every subsequent prefix also extends to an enumeration of $L$, so the identifier must keep outputting $L$ on this enumeration of $L'$. This contradicts identification of $L'$ in the limit and proves Condition~(2). For Condition~(1), if distinct $L,L'$ had infinite intersection, take $\max\{d^*(L),d^*(L')\}$ distinct examples from it. At the end of this prefix the same output would have to be both indices, since the prefix extends to an enumeration of either target.
\end{proof}

Next, we state and prove the analogous characterization for uniform identifiability.

\begin{theorem}[Characterization of Uniform Identifiability]\label{unif-iden-char} Language class $\cL$ is uniformly identifiable in the limit if and only if there exists some $d\in\N$ such that for all {distinct }$L,L'\in\cL$, $\abs{L\cap L'}{<} d$.
\end{theorem}

\begin{proof}[Proof of \cref{unif-iden-char} (Characterization of uniform identifiability)]
    The proof is an easy modification of \cref{non-unif-iden-char}.
    
    \paragraphit{Part 1 (Sufficiency):}
    In our proof of the non-uniform characterization, notice that we got non-uniform bounds $d^*(L_\ell)=\max(d+1,\max_{i<\ell}s_i)$ for each $L_\ell\in\cL$. {Under the stated bound, every proper subset $L'\subsetneq L$ with $L'\in\cL$ has $\abs{L'}=\abs{L\cap L'}<d$.} If $|L\cap L'|<d$ for all {distinct }$L,L'\in\cL$, we see that $d^*(L_\ell)=\max(d+1,\max_{i<\ell}s_i)\leq \max(d+1,d+1)=d+1$. This is uniform over all target languages, so $\cL$ is uniformly identifiable in the limit.

    \paragraphit{Part 2 (Necessity):}
    Let $d^*$ be a uniform threshold. If two distinct languages shared $d^*$ strings, a prefix listing those strings could start an enumeration of either language. The identifier would have to output both indices at that prefix. Hence every pairwise intersection has size less than $d^*$.
\end{proof}

Finally, we prove equivalences between these characterizations and our union form, first in the non-uniform case:

\begin{proof}[Proof of \cref{non-unif-combo-char} (Union form characterization of non-uniform identifiability)]
    We show that this union form characterization is equivalent to the characterization in \cref{non-unif-iden-char}.
    
    \paragraphit{Part 1 (Sufficiency):} Suppose $\cL=\bigcup_{n=1}^\infty \cC_n$ and the conditions in \cref{non-unif-combo-char} are satisfied. Given any {distinct }$L,L'\in\cL$ we must have $L,L'\in\cC_i$ for some $i$, and since $I(\cC_i)<\infty$ their intersection must be finite. This shows that Condition~(1) in \cref{non-unif-iden-char} is satisfied. Next, consider any $L$. Let $L\in\cC_i$ for some $i$. Then by Condition~(2) in \cref{non-unif-combo-char} and the fact that our sequence of classes is non-decreasing, all subsets of $L$ must be contained in $\cC_i$. Then, since $I(\cC_i)<\infty$, these {proper }subsets must have bounded size (otherwise intersections of $L$ with its {proper }subsets would have arbitrarily large size and $I(\cC_i)$ would not be finite). This shows that {Condition~(2)} in \cref{non-unif-iden-char} is satisfied and finishes the sufficiency proof.

    \paragraphit{Part 2 (Necessity):} Suppose all {distinct }languages in $\cL$ intersect finitely and each language has bounded {proper }subsets. {Fix an ordering of $\cL$.} {Here, ``subsets'' means members of $\cL$.} Let $\cC_1$ consist of $L_1$ together with all subsets of $L_1$. Then let $\cC_i$ consist of $\cC_{i-1}$ together with the lowest indexed language in $\cL$ not already added to a class, along with all subsets of that language. {Once all languages have been added, keep the sequence constant.} It is easy to verify that $\cC_{i-1}\subseteq \cC_{i}$ and $\cL=\bigcup_{n=1}^\infty \cC_n$. {Furthermore, $I(\cC_i)<\infty$ for all $i$: each $\cC_i$ consists of subsets of finitely many selected languages, whose pairwise intersections are finite by Condition~(1), while Condition~(2) bounds their proper subsets.} Finally, {the second condition} in \cref{non-unif-combo-char} is satisfied since all subsets of $L$ are added as soon as $L$ is added (and so we never add a language that's a subset of a language we've seen in an earlier class).
\end{proof}

\begin{remark}[Nesting and the second condition in \cref{non-unif-combo-char} are necessary]\label{rem:union-requirements}
Let $A$ be an infinite set of strings and let $x\neq y$ be strings outside $A$.
The collection $\inbrace{A\cup\inbrace{x},A\cup\inbrace{y}}$ is the union of two uniformly identifiable singletons, each closed under sublanguages, but it is not non-uniformly identifiable because its languages share $A$.
Hence the classes $\cC_n$ must be nested.
The collection consisting of $\N$ and disjoint finite sets $B_1,B_2,\ldots\subseteq\N$ with $\abs{B_n}=n$ is the nested union of the uniformly identifiable collections $\cC_n=\inbrace{\N,B_1,\ldots,B_n}$, but it is not non-uniformly identifiable because $\N$ has arbitrarily large proper sublanguages in the collection.
Here the second condition fails, since $B_{n+1}\in\cC_{n+1}\setminus\cC_n$ is a subset of $\N\in\cC_n$; hence this condition cannot be dropped.
\end{remark}

We next show that the intersection-dimension characterization of uniform identification in \cref{unif-combo-char} is equivalent to the pairwise-intersection characterization in \cref{unif-iden-char}.

\begin{proof}[Proof of \cref{unif-combo-char} (Intersection dimension characterization of uniform identifiability)]
    We show that the intersection dimension characterization is equivalent to the characterization in \cref{unif-iden-char}.

    \paragraphit{Part 1 (Sufficiency)} Suppose $I(\cL)<\infty$. This implies for every {distinct }$L,L'\in\cL$, we must have $\abs{L\cap L'}\leq I(\cL)$, therefore satisfying the condition in \cref{unif-iden-char} {for any $d\in\N$ with $d>I(\cL)$}.

    \paragraphit{Part 2 (Necessity)} Suppose there exists $d\in\N$ such that $\abs{L\cap L'}<d$ for all {distinct }$L,L'\in\cL$. By definition, we see that $I(\cL)\leq d<\infty$, which is the condition in \cref{unif-combo-char}.
\end{proof}

\subsection{Full Results and Proofs for \texorpdfstring{$k$}{k}-list Identification in the Limit}\label[appendix]{klist-appendix}

In this section, we present full results and proofs for our results on $k$-list identification in the limit. We begin with a proof of our characterization for non-uniform $k$-list identification.

\begin{proof}[Proof of \cref{non-unif-k-iden-char-unstable}]
    \paragraphit{Sufficiency.} Call $L_j$ consistent if $S_t\subseteq L_j$. If $S_t\in\cL$, include its index first. Fill the remaining slots, up to $k$ in total, with the lowest indices of consistent languages not already on the list. For a finite target $L_\ell$, the list contains $L_\ell$ whenever $|S_t|=|L_\ell|$, and every enumeration eventually reaches this point.

    Now fix an infinite target $L_\ell$. For $I\subseteq\{1,\ldots,\ell-1\}$ write $C_I=L_\ell\cap\bigcap_{i\in I}L_i$, with $C_\varnothing=L_\ell$. Set
    \[
        a_\ell=\max_{|I|=k}|C_I|,\qquad
        b_\ell=\max_{|I|=k-1}\ \max\bigl\{|F|: F\in\cL,\ F\subseteq C_I,\ F\notin\{L_\ell\}\cup\{L_i:i\in I\}\bigr\}.
    \]
    Take every empty maximum to be zero. Condition~(1) makes $a_\ell$ finite. Condition~(2) bounds the inner maximum for each $I$ in $b_\ell$, and there are finitely many choices of $I$.

    Suppose $|S_t|>\max\{a_\ell,b_\ell\}$. At most $k-1$ earlier languages are consistent, since $k$ of them would give $S_t\subseteq C_I$ with $|I|=k$. Thus $L_\ell$ is among the first $k$ consistent languages. Reserving a slot for $S_t$ could displace $L_\ell$ only if exactly $k-1$ earlier languages were consistent and $S_t$ were a class member distinct from all of them and from $L_\ell$. For their index set $I$, the language $F=S_t\subseteq C_I$ would then have $|F|\leq b_\ell$, a contradiction. This gives the threshold $1+\max\{a_\ell,b_\ell\}$.

    \paragraphit{Necessity.} If $k+1$ distinct languages had infinite intersection, choose a common prefix of distinct examples as long as the largest of their thresholds. This prefix extends to an enumeration of each language, so its output list would have to contain all $k+1$ indices.

    Now fix distinct $L_1,\ldots,L_k$ and let $d$ be the largest of their thresholds. Suppose $F\in\cL\setminus\{L_1,\ldots,L_k\}$ is contained in their intersection and $|F|\geq d$. Start an enumeration of $F$ with $d$ distinct strings. Every subsequent prefix still extends to an enumeration of each $L_i$. All $k$ slots are therefore occupied by their indices forever on this enumeration of $F$, contradicting eventual inclusion of $F$. Hence $|F|<d$.
\end{proof}

\begin{theorem}\label{unif-k-iden-char-unstable}
    A countable language class $\cL$ is uniformly $k$-list identifiable in the limit with or without stability if and only if there {exists}  $d\in\N$ such that both of the following conditions hold:
    \begin{enumerate}[itemsep=0pt]
        \item Every intersection of $k+1$ {distinct }languages has size less than $d$.
        \item For every $k$ distinct $L_1,\dots,L_k\in\cL$, each $F\in\cL\setminus\{L_1,\dots,L_k\}$ with $F\subseteq L_1\cap\cdots\cap L_k$ has size less than $d$.
    \end{enumerate}

\end{theorem}

\begin{proof}
    Before $d$ distinct examples have appeared, use the set-based rule from the preceding proof. At the first round with $|S_t|=d$, output all consistent indices in increasing order and keep that list forever. By Condition~(1), at most $k$ languages contain those $d$ strings, and the target is one of them. If the threshold is never reached, the target is finite and has size less than $d$. Eventually $S_t$ equals the target, so the initial rule gives a constant list containing it. This proves uniform identification with stability.

    Conversely, let $d$ be a uniform threshold for either variant. A common prefix of $d$ distinct strings from $k+1$ languages would require all $k+1$ indices in its output list. This proves Condition~(1). For Condition~(2), intersect $L_1,\ldots,L_k$ with the additional class member $F$. The resulting $(k+1)$-fold intersection is exactly $F$, so $|F|<d$.
\end{proof}

Finally, we show a separation between stable and unstable non-uniform $k$-list identification.

\begin{proof}[Proof of \cref{non-unif-k-iden-separation}]
    For $k=2$, the class satisfies \cref{non-unif-k-iden-char-unstable}: any three distinct members include a finite initial segment, and the intersection of any two distinct members is finite. For the separation, fix $k<\infty$ and suppose a stable $k$-list identifier succeeds on the class. Start with the one-term history $(1)$. At each stage, choose an $A_n$ containing the history whose index is absent from the current list. There are infinitely many such initial segments containing the history and only $k$ slots. Continue along an enumeration of $A_n$ that starts with this history, stopping when its index appears. Eventual correctness on $A_n$ guarantees that this happens, so the list changes during the extension. Append the least positive integer still unseen and repeat. The resulting sequence enumerates $\N$ and forces a list change at every stage, contradicting stability on $\N$.
\end{proof}

\subsection{Full Results and Proofs for Approximate Identification in the Limit}\label[appendix]{approx-appendix}

In this section, we present full results and proofs for approximate identification in the limit. Recall that stable and unstable identification coincide here. Any stable identifier is also unstable, and any unstable identifier can be made stable by outputting a fixed representative of the equivalence class of its original output under the equivalence relation of having finite symmetric difference. Since an unstable identifier eventually always outputs languages which have finite symmetric difference with the target, these outputs are in the same equivalence class and hence this procedure will make the identifier converge to a single language, satisfying stability.

Therefore, we only need to prove characterizations for unstable identifiers, which is how we will proceed.

{\citet{lange2008learning} attribute the characterization of classes that are approximately identifiable in the limit to \citet{tabe1995two}.} We give its statement and proof below for completeness. {This characterization uses a ``weak tell-tale'', which only has to distinguish $L$ from its proper sublanguages that differ from it on infinitely many strings.}

\begin{theorem}\label{approx-char}
    Language class $\cL$ is approximately identifiable in the limit (with or without stability) if and only if for every language $L\in\cL$, there exists a ``weak tell-tale'' set $T\subseteq L$ of finite size $\abs{T}<\infty$ such that for all $L'\in\cL$, if $L'\subset L$ then either $T\nsubseteq L'$ or $\abs{L\setminus L'}<\infty$.
\end{theorem}

\begin{proof}[Proof of \cref{approx-char} (Characterization of approximate identifiability)]\label{approx-char-proof}
    Write $L\sim L'$ when $|L\triangle L'|<\infty$, and fix the least-indexed representative of each equivalence class. Choose a weak tell-tale $T_i$ for each $L_i$. Given $S_t$, return the representative of the first $L_i$ with $T_i\subseteq S_t\subseteq L_i$, or index $1$ if no such $i$ exists. On target $L_\ell$, eventually $T_\ell\subseteq S_t$. Consider any earlier $L_i\not\sim L_\ell$. If $L_\ell\nsubseteq L_i$, an example from $L_\ell\setminus L_i$ eventually rules it out. Otherwise $L_\ell\subsetneq L_i$, and the weak tell-tale condition for $L_i$ gives $T_i\nsubseteq L_\ell$, so $L_i$ is never eligible. There are only finitely many earlier indices. The output therefore settles on the representative of $L_\ell$.

    Conversely, suppose $L_\ell$ has no weak tell-tale, and fix an enumeration $x_1,x_2,\ldots$ of $L_\ell$. Starting with the empty history, append $x_s$ at stage $s$ and let $S$ be the content of the history. Failure of the condition gives $F\in\cL$ with $S\subseteq F\subsetneq L_\ell$ and $F\not\sim L_\ell$. Continue along an enumeration of $F$ with this prefix until the identifier outputs a language equivalent to $F$. Any identifier correct on $F$ in the limit must do so. This output is inequivalent to $L_\ell$. All appended examples belong to $L_\ell$, and stage $s$ includes $x_s$, so the resulting sequence enumerates $L_\ell$ and has infinitely many incorrect outputs.
\end{proof}

Next, we prove our characterization of non-uniform approximate identification.

\begin{proof}[Proof of \cref{non-unif-approx-iden-char}]
    Write $L\sim L'$ for finite symmetric difference. Call $L_j$ eligible at round $t$ if $S_t\subseteq L_j$ and there is no $F\in\cL$ with $S_t\subseteq F\subsetneq L_j$ and $F\not\sim L_j$. Output the fixed representative of the least-indexed eligible language, or index $1$ if none is eligible.

    \paragraphit{Sufficiency.} Fix a target $L_i$ and let $b_i\geq1$ be its bound from Condition~(2), so $|F|<b_i$ for every $F\in\cL$ with $F\subsetneq L_i$ and $F\not\sim L_i$. Set
    \[
        D_i=\max\Bigl\{b_i,\ 1+\max_{j<i:\,L_j\not\sim L_i}|L_i\cap L_j|\Bigr\},
    \]
    with empty maximum zero. Condition~(1) makes every intersection in this maximum finite. When $|S_t|\geq D_i$, the target is eligible and no earlier inequivalent language is consistent. The output is therefore the target's representative. If $L_i$ is finite, eventually $S_t=L_i$. At that point $L_i$ is eligible, and every consistent infinite candidate has $L_i$ as an inequivalent proper sublanguage containing $S_t$. Thus all eligible candidates are finite and have the same representative as $L_i$. This proves eventual correctness and stability even when $|L_i|<D_i$.

    \paragraphit{Necessity.} Let $d^*(L)$ be the threshold on $L$. If $L\not\sim L'$ had infinite intersection, a prefix of $\max\{d^*(L),d^*(L')\}$ distinct strings from the intersection would require its output to be equivalent to both targets. For Condition~(2), suppose $F\in\cL$ satisfies $F\subsetneq L$, $F\not\sim L$, and $|F|\geq d^*(L)$. Start an enumeration of $F$ with $d^*(L)$ distinct examples. Every subsequent prefix still extends to an enumeration of $L$, forcing all outputs along this continuation to be equivalent to $L$. This contradicts eventual correctness on $F$.
\end{proof}

We then present and prove the analogous characterization for uniform approximate identification:

\begin{theorem}\label{unif-approx-iden-char}
    Language class $\cL$ is uniformly approximately identifiable in the limit (with or without stability) if and only if there exists some $d\in\N$ such that both of the following hold:
    \begin{enumerate}
        \item For each $L\in\cL$, $|L'|<d$ for every $L'\in\cL$ with $L'\subsetneq L$ and $|L\setminus L'|=\infty$.
        \item For all $L,L'\in\cL$, either $\abs{L\cap L'}<d$ or $|L\triangle L'|<\infty$.
    \end{enumerate}
\end{theorem}

\begin{proof}
    In the preceding proof, take $b_i=d$ for every target. For each earlier $L_j\not\sim L_i$, Condition~(2) gives $|L_i\cap L_j|<d$. Since $d\geq1$, the displayed threshold $D_i$ is at most $d$, including when there are no earlier inequivalent candidates. The same identifier therefore works with uniform threshold $d$ and stabilizes on every target.

    Conversely, let $d$ be a uniform threshold. If two inequivalent languages shared $d$ strings, the output on a prefix listing them would have to be equivalent to both languages. This proves Condition~(2). For $L'\subsetneq L$ with $L'\in\cL$ and $|L\setminus L'|=\infty$, apply Condition~(2) to $L,L'$. Their intersection is $L'$, proving Condition~(1).
\end{proof}

Lastly, we show why the language class of one representative from each equivalence class can be non-uniformly identifiable, but the original language class may fail to be non-uniformly approximately identifiable. Consider the language class $\{\N\}\cup\{A\subset\N:A\text{ is nonempty and finite}\}$. Then $\tilde{\cL}=\{\N,\{1\}\}$ is a language class consisting of one representative from each equivalence class. $\tilde{\cL}$ is clearly non-uniformly identifiable in the limit, but the original language class does not satisfy the conditions of \cref{non-unif-approx-iden-char} (or even those of \cref{approx-char}). Hence the structure within and between the entire equivalence class matters and we cannot just take one representative from each equivalence class.

\subsection{Full Results and Proofs for Identification in the Limit with Colors}\label[appendix]{colors-appendix}

In this section, we present full results and proofs for identification in the limit with colors.

We encode each string together with its observed color sequence.

\begin{definition}
    Given a coloring scheme $\{c_L\}_{L\in\cL}$, let $\overline L=\{(x,c_L(x)):x\in L\}$ and let the \emph{dual class} be $\overline{\cL}=\{\overline L:L\in\cL\}$. Only countably many such pairs occur, so we can encode them over a finite alphabet.
\end{definition}

Projection onto the first coordinate gives a bijection between enumerations of $\overline L$ and colored enumerations of $L$, preserving the number of distinct examples in every prefix. Moreover, $|\overline L\cap\overline{L'}|=|B(L,L',c)|$, and $\overline{L'}\subsetneq\overline L$ holds exactly when $L'\subsetneq L$ and $c_{L'}(x)=c_L(x)$ for every $x\in L'$. In that case $|\overline{L'}|=|L'|$. Applying \cref{non-unif-iden-char} to $\overline{\cL}$ proves \cref{non-unif-iden-color-char}. Applying \cref{unif-iden-char} gives the uniform characterization below.

\begin{theorem}[Characterization of uniformly identifiable classes with colors\protect]\label{unif-iden-color-char}
    Language class $\cL$ is uniformly identifiable in the limit with coloring functions $\{c_L\}_{L\in\cL}$ if and only if there exists $d\in\N$ such that $\abs{\{x\in L\cap L':c_L(x)=c_{L'}(x)\}}<d$ for all distinct $L,L'\in\cL$.
\end{theorem}

Next, we present our results on colorability. First, we present our positive result for trace colorings that make every class non-uniformly identifiable:

\begin{proof}[Proof of \cref{non-unif-idep-trace-color}]
    Fix an ordering $\cX=\{x_1,x_2,\dots\}$. Let
    \[
    \tr_L(u) = \begin{cases}
      \ind_{\abs{L}=\infty} & \text{if } \abs{u} = {0}, \\
      \ind_{{x_{|u|}}\in L} & \text{if } \abs{u} \geq {1}\,.
    \end{cases}
    \]
Consider any $L,L'\in\cL$ with $L\neq L'$. Since these two languages disagree on some example $x_j$, their colors will differ on all strings of length at least ${j}$, so their colored intersection will be finite. Now consider $L'\subset L$ {with $\overline{L'}\subset\overline L$}. We just showed that the colored intersection of $L'$ and $L$ must be finite, so $|L'|<\infty$. {If $L$ is infinite, its color at the empty prefix differs from that of $L'$ on every string, contradicting $\overline{L'}\subset\overline L$.} Hence there are never any proper colored subsets {of infinite languages; those of finite languages have size at most $|L|$}. Therefore, under this coloring, all countable collections become non-uniformly identifiable with these trace colors.
\end{proof}

Next, we show that not all collections are colorable with trace colors to be uniformly identifiable in the limit (and leave the full characterization as an open question).

\begin{proposition}\label{trace-color-sep}
    The language class $\cL=\{2\N,2\N\cup\{1\},2\N\cup\{3\},2\N\cup\{5\},\dots\}$ is not uniformly identifiable in the limit with any collection dependent trace coloring scheme using a finite palette.
\end{proposition}

\begin{proof}[Proof of \cref{trace-color-sep}]
    Suppose $\cL$ were uniformly identifiable in the limit by color traces with uniform bound $d^*$. Choose $d^*+1$ distinct examples from $2\N$. Since the palette is finite, there are only finitely many ways to color these $d^*+1$ examples. However, there are infinitely many languages in $\cL$ sharing these examples, and so two languages must have colored intersection at least $d^*+1$, contradicting colored uniform identification with bound $d^*$.
\end{proof}

Moving on to terminal colorings, we present here a proof of our characterization of classes that are colorable with terminal colorings to be non-uniformly identifiable (which we recall are those collections with finite intersections of $k+1$ languages).

\begin{proof}[Proof of \cref{non-unif-color-dep-term-char}]
    Suppose $k+1$ distinct languages have infinite common intersection. At each string in this intersection some pair receives the same terminal color. There are only $\binom{k+1}{2}$ pairs, so one pair agrees on infinitely many strings, contradicting Condition~(2) of \cref{non-unif-iden-color-char}.

    Conversely, enumerate $\cL=\{L_1,L_2,\ldots\}$. For each $x$, list the infinite languages containing $x$ in increasing index order and assign the language in position $r$ the terminal color $r\bmod k$ at $x$. If infinite languages $L_a,L_b$ with $a<b$ agree at $x$, their positions differ by at least $k$. Thus $x$ belongs to a $(k+1)$-fold intersection that includes $L_a,L_b$ and $k-1$ languages with indices strictly between $a$ and $b$. There are finitely many such intersections and each is finite by hypothesis. Hence every pair of infinite languages agrees on only finitely many strings. A pair involving a finite language also has finite agreement.

    For a finite language $F$, choose a coloring of $F$ different from $c_{L_j}|_F$ for every infinite $L_j\supseteq F$ with $j\leq |F|$. At most $|F|$ restrictions are forbidden, whereas $k^{|F|}>|F|$. An infinite $L_j$ can therefore have a proper encoded sublanguage only from a finite $F$ of size less than $j$: an infinite encoded sublanguage would contradict finite pairwise agreement. For a finite parent, its own size bounds every sublanguage. Both conditions of \cref{non-unif-iden-color-char} hold for this terminal coloring.
\end{proof}

We also show that these coloring functions must be collection dependent:

\begin{proposition}\label{no-ind-term-coloring-non-unif}
    Consider any collection independent {terminal }coloring scheme $\{c_L\}_{L\subset \Sigma^*}$ {over a finite palette of $k\geq2$ colors}. Then one can always find a subset of languages which satisfies every $k+1$ intersections being finite yet is not non-uniformly identifiable with colors given by $\{c_L\}_{L\subset \Sigma^*}$.
\end{proposition}

\begin{proof}
    Consider any $k+1$ distinct {languages} $L_1,\dots, L_{k+1}$ which intersect on an infinite set $A$. For every string in this infinite set, two languages must color this string in the same way. There are only finitely many languages, so there must be two languages $L_i,L_j$ which color infinitely many strings in $A$ the same color, making the two-language collection $\{L_i,L_j\}$ (which satisfies every $k+1$ intersections being finite) not non-uniformly identifiable in the limit.
\end{proof}

Lastly, we show that upgrading the bounds from \cref{non-unif-color-dep-term-char} to be uniform does not achieve uniform identifiability (unlike our other results).

\begin{proof}[Proof of \cref{terminal-sep}]
    \label{terminal-sep-proof}
    We want to construct a language class such that each individual triplet of languages intersects on a small subset, but in aggregate there are so many strings that intersections are forced to be unbounded no matter what finite-palette coloring scheme is used. %

    For each prime $p$, encode as strings the $p^3$ polynomials $f(x)=ax^2+bx+c$ where $a,b,c\in\mathbb{F}_p$ (where $\mathbb{F}_p$ is the field with $p$ elements). Then consider $p^2$ languages where $L_{(u,v)}=\{f:f(u)=v\}$ for all $u,v\in\mathbb{F}_p$. Do this for all primes (encoding the polynomials such that the strings are disjoint for each prime).

    Since three distinct points lie on at most one shared polynomial, intersections of three distinct languages have size at most one and hence three-wise intersections are uniformly bounded in size. However, we now show that even this is not enough to achieve uniform colorability by any finite-palette terminal coloring scheme.

    Consider any terminal coloring of this language class using a palette size of $k$. Consider a fixed prime $p$. Each polynomial $f$ appears in $p$ languages (one for each input $u$). Let $n_1,\dots, n_k$ be how many times $f$ is colored by each color within these $p$ languages. Then the number of pairwise intersections $f$ contributes to in the dual language class is 
    \begin{align*}
        \sum_{i=1}^{k}\binom{n_i}{2}
        &~~=~~\frac{1}{2}\sum_{i=1}^k(n_i^2-n_i)\\
        &~~=~~\frac{1}{2}\inparen{\sum_{i=1}^kn_i^2-p}\\
        &~~{\geq}~~\frac{1}{2}\inparen{\frac{p^2}{k}-p}\,.
    \end{align*}

    Then multiplying by $p^3$ counts the total size of pairwise intersections in the dual language class within the $p^2$ languages created from $p$. If there existed a uniform bound $S$ on the intersection sizes of the dual language class, then we must have
    \begin{align*}
        S\cdot\binom{p^2}{2} &~~\geq~~ \frac{p^3}{2}\inparen{\frac{p^2}{k}-p}
        \implies 
        S~~\geq~~ \frac{p}{p^2-1}\inparen{\frac{p^2}{k}-p}\,.
    \end{align*}

    However, the right-hand side is unbounded as $p\to\infty$, which shows that no finite-palette terminal coloring scheme can make this language class uniformly identifiable in the limit with colors.
\end{proof}

Note that all languages here are finite. If we wanted a collection of infinite languages, then we could simply add a separate infinite set of strings to each language such that these infinite sets are pairwise disjoint.

\subsection{Full Results and Proofs for Identification in the Limit with Negative Examples}\label[appendix]{negative-examples-appendix}

In this section, we present full results and proofs for identification in the limit with negative examples. Again, we begin with a proof of our characterization of non-uniform identification:

\begin{proof}[Proof of \cref{non-unif-neg-iden-char} (Characterization of non-uniform identifiability with negative examples)]
    Given a labeled prefix, output the least index of a consistent language (or index $1$ if there is none). Write $A(L,L')=(L\cap L')\cup(L^C\cap L'^C)$ for the set on which the labels agree. On target $L_\ell$, take
    \[
        d^*(L_\ell)=1+\max\bigl(\{0\}\cup\{|A(L_i,L_\ell)|:i<\ell\}\bigr).
    \]
    The maximum is finite and the threshold is positive even for $\ell=1$. Once $d^*(L_\ell)$ distinct examples have appeared, every earlier candidate has disagreed on a label, while $L_\ell$ is still consistent. Every enumeration of the example space reaches this threshold.

    Conversely, if distinct $L,L'$ agree on infinitely many labels, choose $\max\{d^*(L),d^*(L')\}$ distinct examples on which they agree. The same labeled prefix extends to an enumeration for either target. At its last round the identifier would have to output both indices.
\end{proof}

Next, we state and prove the analogous uniform characterization:

\begin{theorem}\label{unif-neg-iden-char}
    Language class $\cL$ is uniformly identifiable in the limit with negative examples if and only if there exists some $d\in\N$ such that for all {distinct }$L,L'\in\cL$, $\abs{(L\cap L')\cup (L^C\cap L'^C)}<d$.
\end{theorem}

\begin{proof}
    Under the uniform bound $|A(L,L')|<d$ for distinct $L,L'$, the threshold in the preceding proof is at most $d$ for every target, including the first. Conversely, if $d$ is a uniform threshold, no two distinct languages can agree on $d$ labels. A prefix listing those $d$ distinct examples with their common labels would require two different outputs at the same round.
\end{proof}

Lastly, we note that non-uniformly identifiable classes when using negative examples are a strict subset of those that are non-uniformly identifiable in the standard setting (with only positive examples). If \cref{non-unif-neg-iden-char} holds, any two distinct languages have finite intersection. Moreover, two finite languages would have infinitely many common negative examples, so $\cL$ contains at most one finite language. Every proper sublanguage $L'\in\cL$ of $L$ is finite, since $L'=L\cap L'$, and thus there is at most one such $L'$. Its size gives the bound required by \cref{non-unif-iden-char}.

We give an example of a language class which is non-uniformly identifiable with only positive examples but not when using negative examples in \cref{negative-identification-subsection}.

\newpage

\end{document}